\documentclass[aps,prl,floatfix,twocolumn,10pt,superscriptaddress]{revtex4} 
\usepackage{amssymb,amsfonts,dsfont}
\usepackage{bbold}
\usepackage{times} 
\usepackage{graphicx} 
\usepackage{bm} 
\usepackage{amsmath} 
\usepackage{accents} 
\usepackage{epic}
\usepackage{wrapfig}
\usepackage[dvipsnames]{xcolor}

\begin{document}
\title{Giant exchange interaction in an excitonic insulator monolayer}

\author{Claudia Cardoso}
\affiliation{Istituto Nanoscienze---CNR, S3, Via Campi 213a, 41125 Modena, Italy}
\author{Daniele Varsano}
\affiliation{Istituto Nanoscienze---CNR, S3, Via Campi 213a, 41125 Modena, Italy}
\author{S. Samaneh Ataei}
\affiliation{Dept of Physics, Kharazmi University,  15719-14911 Tehran, Iran}
\author{Elisa Molinari}
\affiliation{Dipartimento di Scienze Fisiche, Informatiche e Matematiche (FIM), Universit\`a degli Studi di Modena e Reggio Emilia, Modena, Italy}
\affiliation{Istituto Nanoscienze---CNR, S3, Via Campi 213a, 41125 Modena, Italy}
\author{Gianluca Delgado}
\affiliation{Dept of Physics, University of Washington, 98195-1560 Seattle, WA}
\author{Eric Lester}
\affiliation{Dept of Physics, University of Washington, 98195-1560 Seattle, WA}
\author{David H. Cobden}
\affiliation{Dept of Physics, University of Washington, 98195-1560 Seattle, WA}
\author{Massimo Rontani}
\email{massimo.rontani@cnr.it}
\affiliation{Istituto Nanoscienze---CNR, S3, Via Campi 213a, 41125 Modena, Italy}

\begin{abstract}
The excitonic insulator is the long sought-after permanent Bose-Einstein condensate of excitons, electron-hole pairs bound by Coulomb interactions, which promises novel forms of superfluidity. Usually, the charge order driven by excitons couples with a lattice distortion, disrupting the electronic coherent behavior. By this reasoning the prominent monolayer candidate, WTe$_2$, should exhibit charge order in the form of a density wave. Surprisingly, however, none has been observed in experiment. We show that this is naturally explained as a result of an unusual giant exchange interaction enhanced by spin-orbit coupling, which makes the condensing excitons purely spin polarized, breaking the crystal periodicity without electronic polarization. We further suggest that the excitonic ground state is invariant under time reversal, hence there is also no spin order. We  predict that some of the collective excitations have acoustic dispersion and point to possible spin superfluidity.    
\end{abstract}

\maketitle

The excitonic insulator (EI) is the long sought-after condensed phase of excitons, electron-hole ($e$-$h$) pairs bound by Coulomb attraction \cite{Keldysh1964,Cloizeaux1965,Kohn1967,Halperin1968}. 
In contrast to exciton ensembles that establish macroscopic quantum coherence after optical pumping \cite{Butov2002a,Kasprzak2006,High2012,Anankine2017}, in the EI phase excitons form spontaneously. 
The EI has been hotly pursued in two-dimensional and layered materials \cite{DiSalvo1976,Bucher1991,Khveshchenko2001,Cercellier2007,Drut2009,Gamayun2009,Feldman2009,Rohwer2011,Freitag2012,Velasco2012,Bao2012,Rodin2013,Fogler2014,Sun2015,Varsano-Rontani2017,Kogar-Abbamonte_2017,Kono2017,Burg2018,Varsano2020,Wang2020,Ataei2021,Ma2021,Rickhaus2021,Bretscher2021,Shi2022,Sun2022,Jia2022,Gao2023,Pulci2023,Gao2024,Hossain2025,DAlessio2026}, 
where reduced dimensionality and screening enhance exciton binding, making the critical temperature for EI formation higher \cite{Fogler2014}, without the need for a magnetic field as used in earlier studies \cite{Spielman2000,Eisenstein2004,Nandi2012}.

Interest in the EI stems largely from its similarity \cite{Blatt1962,Moskalenko1962,Choksy2023} to
the superconducting state---the condensate \cite{Stringari2003,Legget2006} of electron-electron (Cooper) pairs \cite{BCS1957}. Whereas Cooper pairs carry twice the electron charge and sustain a dissipationless electric current, excitons are electrically neutral but may carry spin or electric dipole moment, which could lead to novel forms of 
coherent transport \cite{Halperin1968,Portengen1996b,Eisenstein2004,Rontani2005a,Littlewood2008,Rontani2013,ZSun2021,ZSun2024}.
However, exciton superfluidity is elusive, because ubiquitous perturbations pin the phase of the macroscopic wave function preventing excitons from flowing coherently \cite{Halperin1968,Kohn1970,Guseinov1973,Cooper2020}. 

EI systems presently studied are mostly bilayers, in which the electrons and holes are spatially separated to minimize recombination by interlayer tunneling that is detrimental to superfluidity \cite{Eisenstein2004,Fogler2014,Liu2017,Li2017,Du2017,Burg2018,Rickhaus2021,Ma2021,Liu2022,Shi2022,Amelio2023,Qi2025}. A drawback of the bilayer setup is that the condensate can hardly be accessed by external probes such as light \cite{Osterkorn2025}: electrons and holes do not overlap and hence the dipole matrix element vanishes.
In contrast, in a monolayer system, the charge (or spin) polarization of the exciton is built into the condensate and makes it responsive to external probes of the density. However, the superfluidity is disrupted if a lattice distortion accompanies the putative EI phase transition
\cite{DiSalvo1976,Kogar-Abbamonte_2017,Guster2018,Hedayat2019,Zhou2020, Kono2017,Kaiser2018,Nakano2018,Yan2019,Windgaetter2021,Bretscher2021,Rosenberg2026}. 

\begin{figure}[t]
 \includegraphics[width=0.47\textwidth]{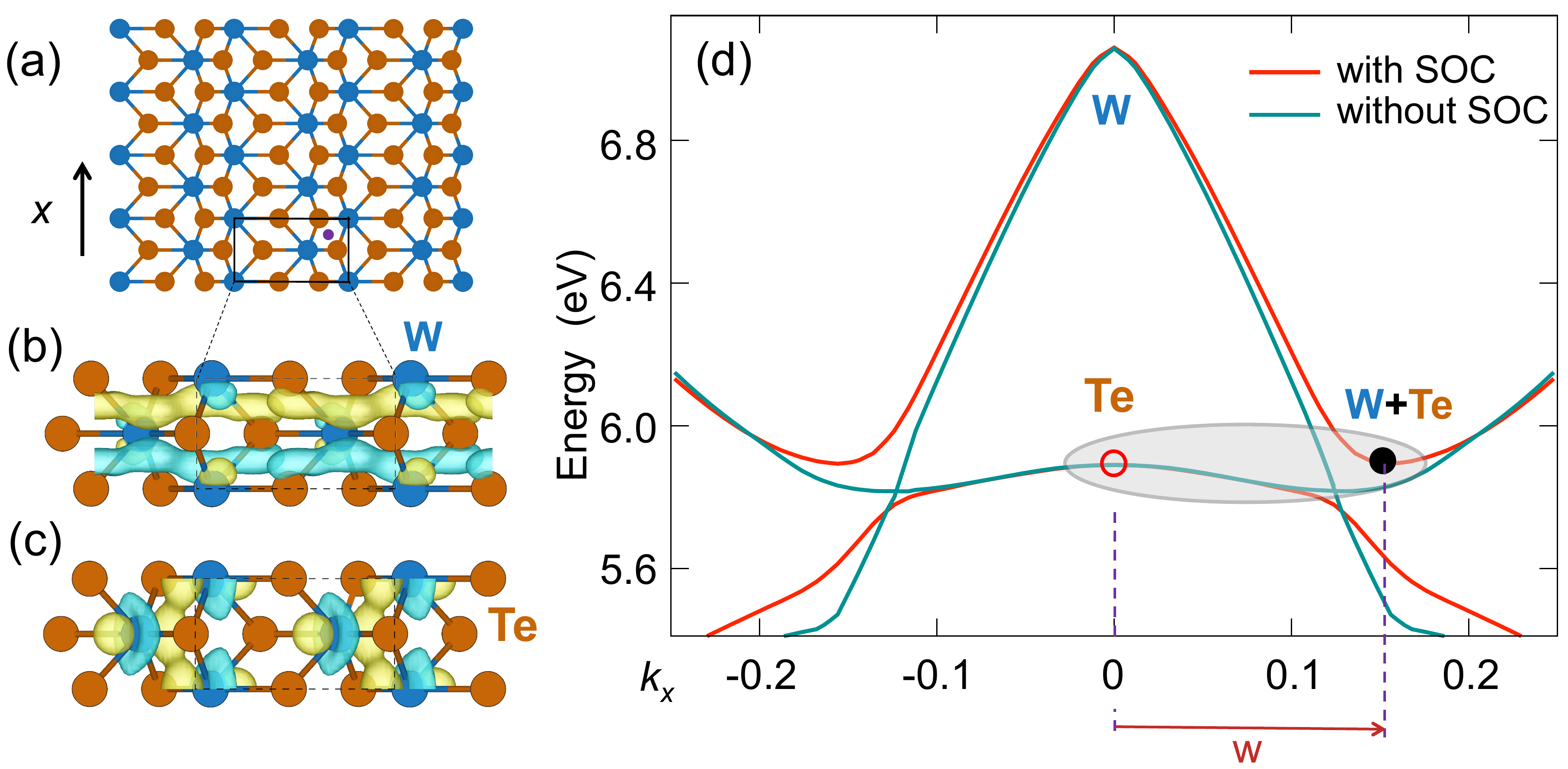}
\caption{Orbital character of DFT energy bands. (a) Sketch of T$'$ crystal structure, top view. The blue (orange) color labels W (Te) atoms. The violet dot is a center of inversion. The black rectangular frame is the unit cell, whose sides are the $a$ (along $x$) and $b$ (along $y$) lattice constants, respectively. (b) Wave function of $v$ band Bloch state at $\Gamma$, $\chi_{\text{Te}}(\mathbf{r})$. The yellow (cyan) color signifies a positive (negative) amplitude. The state is even under inversion, $I$, and odd under screw displacement, $C_{2x}$. (c) Wave function of the $c$ band Bloch state at $\Gamma$, $\chi_{\text{W}}(\mathbf{r})$. It is even under both $I$ and $C_{2x}$. (d) Band structure along the $\Gamma$X direction. Red (cyan) curves are obtained by including (neglecting) SOC. The sketch illustrates that the exciton of momentum $\mathbf{w}$ is made of a hole at the $v$ band top and an electron at the $c$ band bottom. The units of $k_x$ and $k_y$ axes are $2\pi/a$ and $2\pi/b$, respectively. \label{Fig1_short}}
\end{figure}

In this Letter we investigate the prominent monolayer
EI candidate, WTe$_2$ \cite{Sun2022,Jia2022}, which exhibits a comparatively large gap of more than 40 meV \cite{Sun2022}. Since the lowest-energy excitons have finite momentum  [Fig.~\ref{Fig1_short}(d)], an electronic charge density wave (CDW) crystal with wave vector $\mathbf{w}$ is immediately anticipated. However, no charge modulation or lattice distortion has been observed in the bulk \cite{Sun2022,Delgado2026} (except near sample edges \cite{Watson2025}). It has been proposed that the EI phase is magnetic, exhibiting spin instead of charge texture \cite{Kwan2021,Sun2022,Wang2023,ParraMartinez2025}. Here, we show that the absence of charge order has a simpler explanation: the hybridization of the conduction ($c$) and valence ($v$) bands, induced by the strong spin-orbit coupling (SOC), leads to an exciton polarization that distorts the spin density but not the charge. The decoupling of the spin and charge polarizations in this situation is unusual and remarkable, as SOC usually mixes them. 

We develop a mean-field theory of the EI in monolayer WTe$_2$  based on first-principles ingredients, and show that it accounts
for the measured dependence of the chemical potential on doping and temperature (Fig.~\ref{f:mu}). Importantly, we find that the theory  does not predict a broken symmetry, apart from gauge symmetry.
This is due to the simultaneous condensation of two flavors of degenerate excitons (of momenta $\mathbf{w}$ and $\mathbf{-w}$, respectively), whose spin polarizations are oriented in an arbitrary manner.  
We predict the ground state to be invariant under time reversal and devoid of magnetic structure, because of exciton-exciton correlations. Furthermore, we suggest that monolayer WTe$_2$ might exhibit superfluid behavior, irrespective of the broken symmetry. The reason is the occurence of acoustic-like collective excitations that are not gapped by the intrinsic terms of the Hamiltonian. We refer to an accompanying long paper for the full derivation of our results \cite{long2026}.    

The nature of the exciton driving the EI instability rests on the symmetry of the monolayer structure [Fig.~\ref{Fig1_short}(a)], i.e., its effect on electron states close to Fermi energy.
In the absence of SOC, the spin degenerate $c$ and $v$ bands [cyan curves in Fig.~\ref{Fig1_short}(d)] cross at the twin Dirac points located on the $\Gamma$X cut of the Brillouin zone. The band crossing complies with the invariance of the $\Gamma$X line under the screw-axis operation, $C_{2x}$, namely a $\pi$ rotation plus a half-period translation, $a/2$, along the $x$ axis \cite{Muechler2016}.
SOC opens a gap through the hybridization of $c$ and $v$ bands [red curves in Fig.~\ref{Fig1_short}(d)], which 
endows the Bloch states with a peculiar spin structure \cite{Zhang2014b}, as we illustrate below
within the envelope function approximation. 

We derive from density functional theory (DFT) the $v$ and $c$ states at $\Gamma$ as linear combinations of $p$- and $d$-like orbitals, $\chi_{\text{Te}}(\mathbf{r})$ [Fig.~\ref{Fig1_short}(b)] and $\chi_{\text{W}}(\mathbf{r})$ [Fig.~\ref{Fig1_short}(c)], which are localized on Te and W atomic sites, respectively. The orbitals $\chi_{\text{Te}}$ and $\chi_{\text{W}}$ span the Bloch states of momentum $\mathbf{k}$ and band $\alpha=c,v$, and the smaller the $\left|\mathbf{k}\right|$ the higher their accuracy \cite{Kohn1955}. On the $\Gamma$X axis, we label double degenerate states with the
eigenvalues of the $C_{2x}$ operation, $i\zeta \exp{(ik_xa/2)}$, with $\zeta=\pm 1 $. 
Since $\chi_{\text{Te}}$ and $\chi_{\text{W}}$  
acquire opposite signs under the screw-axis rotation [cf.~Figs.~\ref{Fig1_short}(b-c)], 
the (physical) spin is polarized along $x$ but has opposite directions on the W and Te sublattices. The Bloch states read:   
\begin{eqnarray}
&&\varphi_{\alpha,\mathbf{k},\zeta}(\mathbf{r},s_z)=\Big[(-1)^{(\zeta+1)/2}\,\bar{u}_{\alpha}(\mathbf{k})\;
\chi_{\text{W}}(\mathbf{r})\;\chi_{\sigma_x=\zeta}(s_z) \nonumber \\
&&\quad +\quad \bar{v}_{\alpha}(\mathbf{k})\;
\chi_{\text{Te}}(\mathbf{r})\;\chi_{\sigma_x=-\zeta}(s_z)
\Big]e^{i\mathbf{k}\cdot\mathbf{r}}. \label{eq:alpha}
\end{eqnarray}
Here $\chi_{\sigma_x}(s_z)$ is the spinor polarized along $x$ with 
eigenvalue $\sigma_x=\pm 1$, and $s_z=\pm 1/2$ is the spin projection along $z$.  
Since both $\chi_{\text{Te}}$ and $\chi_{\text{W}}$ are
even under inversion [Figs.~\ref{Fig1_short}(b-c)], the simplest symmetry-allowed SOC term is independent of $\mathbf{k}$.
In turn, the hybridization coefficients,
$\bar{u}_{\alpha}(\mathbf{k})>0$ and $\bar{v}_{\alpha}(\mathbf{k})>0$ (with $\bar{u}^2 + \bar{v}^2=1$),  
are spin independent,
hence the (arbitrary) spin polarization of a wave packet
is a {\it constant of the motion on each sublattice}.  
As we show in \cite{long2026}, the electron feels no spin-orbit field on the atom site, but SOC forces opposite spin polarizations on the two sublattices (this behaviour also occurs in altermagnetism \cite{Zhang2014b,Smejkal2022,Krempasky2024,Zhu2024alter}).    
We infer $\bar{u}_{\alpha}(\mathbf{k})$ and $\bar{v}_{\alpha}(\mathbf{k})$ for all $\mathbf{k}$'s from the DFT calculation, which includes SOC non perturbatively. 
As the system is centrosymmetric, we extend the representation \eqref{eq:alpha} throughout  the Brillouin zone. 

The wave function, $\psi(x_e; x_h)$, of the exciton  responsible for the EI instability is a coherent superposition 
of holes ($h$) at the $v$ band top and electrons ($e$) at the $c$ band bottom, displaced in momentum by $\mathbf{w}$ [Fig.~\ref{Fig1_short}(d)]:
\begin{equation}
\psi_{\zeta_e;\zeta_h}(x_e; x_h)=\sum_{\mathbf{k}}\psi_{\zeta_e;\zeta_h}\!(\mathbf{k})\,\varphi_{c,\mathbf{k+w},\zeta_e}(x_e)\;
\varphi^*_{v,\mathbf{k},\zeta_h}(x_h). \label{eq:exciton}
\end{equation}
Here $\psi(\mathbf{k})$ is the exciton envelope in $\mathbf{k}$ space, and $x\equiv(\mathbf{r},s_z)$.
In the absence of SOC and exchange effects, the exciton energy is four-fold degenerate with respect to $\zeta_e=\pm 1$ and $\zeta_h=\pm 1$ with obvious definitions. This degeneracy may be lifted by the screened (direct) and unscreened (exchange) terms of $e$-$h$ Coulomb attraction.
As the direct term is $\zeta$-independent (the spin is conserved on each sublattice), only the exchange interaction matters.

Since the exciton has finite momentum and reduced dimensionality, the exchange force has a short range \cite{Pikus1971} and affects $\psi$ only for overlapping $e$ and $h$, $x_e\approx x_h \equiv x$. The `contact' wave function is the sum of two terms, $\psi(x; x)
\approx \psi^0 + \psi^{\text{hybr}}$.
The first term, $\psi_0$, is proportional to the product of W and Te orbitals,
$\psi^0\sim \chi_{\text{W}}(\mathbf{r})\,\chi^*_{\text{Te}}(\mathbf{r})$. This term is generic, and corresponds to the projection of $e$ and $h$ states onto their pristine orbital components. 
The second term, which is unusually large due to the unique condition of SOC mixing of the $c$ and $v$ bands, comes from the orbital hybridization of $c$ states:
\begin{equation}
\psi^{\text{hybr}}_{\zeta_e;\zeta_h}(x;x)\approx
F_{\text{Te}}\; e^{i\mathbf{w}\cdot\mathbf{r}}\,\chi_{\sigma_x=-\zeta_e}\!(s_z)\,\chi^*_{\sigma_x=-\zeta_h}\!(s_z)\,\left|\chi_{\text{Te}}(\mathbf{r})\right|^2.
\label{eq:diag}
\end{equation}
Here the contact envelope, $F_{\text{Te}}$---inferred from the sum over $\mathbf{k}$ in \eqref{eq:exciton}, is modulated in space by an oscillation of period
$2\pi/\left|\mathbf{w}\right|\approx 7a$ \cite{nota_FTe}. Since $\chi_{\text{Te}}$ and 
$\chi_{\text{W}}$ are orthogonal (and the sizes of the contact envelopes of $\psi^0$ and $\psi^{\text{hybr}}$ are comparable), we neglect the $\psi^0$ term throughout writing $\psi(x;x)\approx \psi^{\text{hybr}}(x;x)$.

The maximum exchange energy gain, $J$, is obtained by enhancing the $e$-$h$ wave function overlap. The lowest-energy exciton minimizes  
the repulsive electrostatic self-energy \cite{AndersonBook}, 
\begin{equation}
J=e^2\int d\mathbf{r}\int d\mathbf{r'}\varrho_{cv}(\mathbf{r})\,\varrho_{cv}^*(\mathbf{r'})/\left|\mathbf{r-r'}\right|\;,
\end{equation}
of the  
displaced charge,
\begin{equation}
\varrho_{cv}(\mathbf{r})=\sum_{s_z}\psi(\mathbf{r},s_z;\mathbf{r},s_z).
\end{equation}
It is easy to check that, among the four flavors $\psi_{\zeta_e;\zeta_h}$  occurring in   
\eqref{eq:diag}, three of them allow for the complete suppression of the displaced charge, $\varrho_{cv}(\mathbf{r})=0$, corresponding to the total spin projection $S_x=1,0,-1$  \cite{nota_triplet}.
Therefore, $\psi$ is a pure spin triplet on the sublattice. The singlet state, $\psi_{S=0}=
1/\sqrt{2}\left(\psi_{1,1}+\psi_{-1,-1}\right)$, is higher in energy, as $\varrho_{cv}(\mathbf{r})\sim e^{i\mathbf{w}\cdot\mathbf{r}} \left|\chi_{\text{Te}}(\mathbf{r})\right|^2$ is a travelling CDW. The isotropy of spin space, effective in spite of strong SOC, is pivotal to decoupling the spin and charge exciton polarizations.

\begin{figure}[t]
 \includegraphics[width=0.44\textwidth]{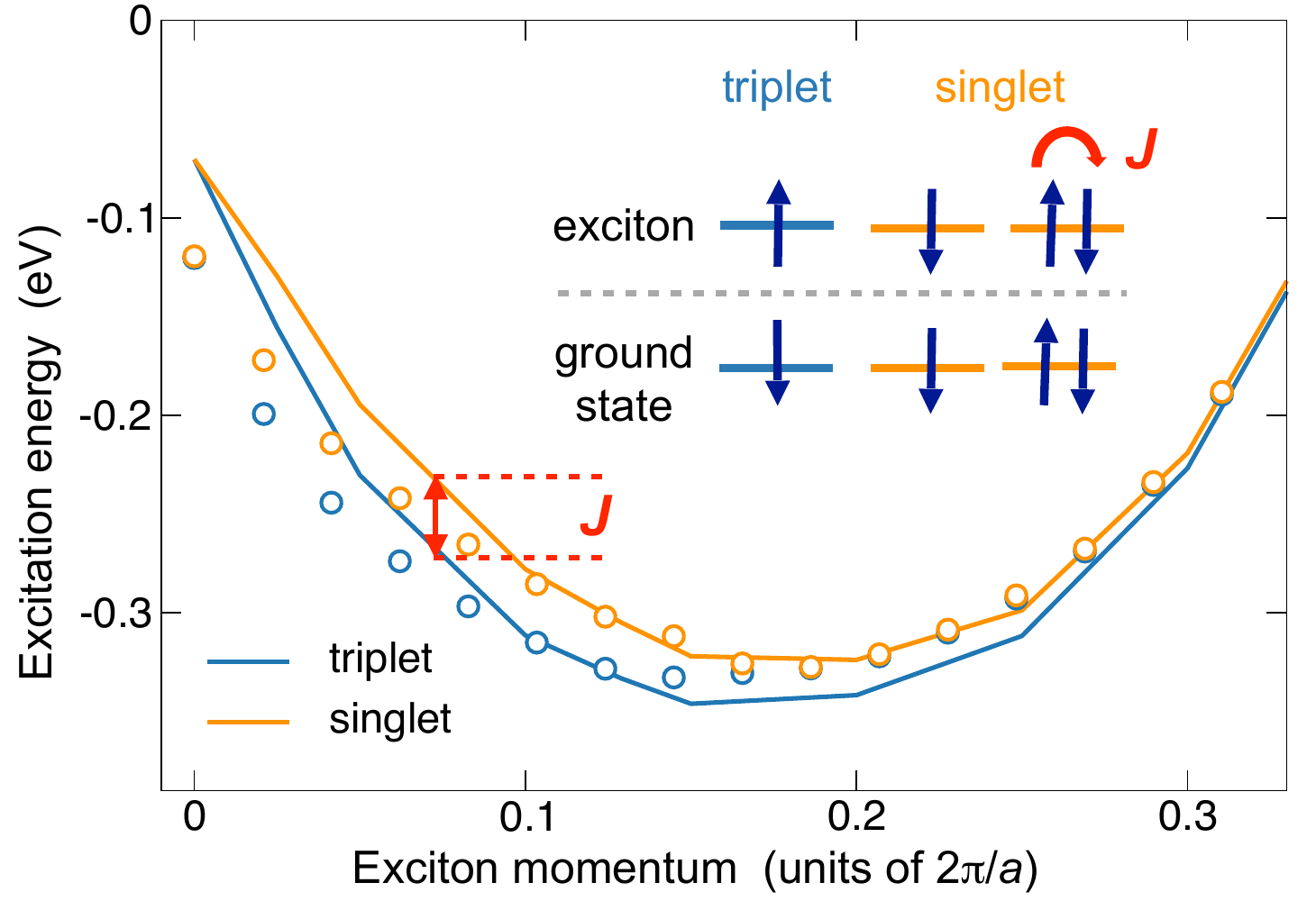} 
\caption{Exciton dispersion and exchange interaction. Excitation energy vs exciton momentum, from both first-principles (dots) and envelope-function (solid lines) approaches. The lowest branch (blue colour) is three-fold degenerate within numerical accuracy. The negative excitation energy points to the EI instability. Inset: sketch of overlapping $e$ and $h$ on a Te sublattice site, whose behavior is at the origin of the giant exchange interaction, $J$.  \label{Fig2_short}}
\end{figure}

Within the unit cell, $J$ is the Hartree self-energy of the $\chi_{\text{Te}}$ orbital (reduced by $F^2_{\text{Te}}$), presumably large. This is confirmed by the predicted exciton dispersion shown in Fig.~\ref{Fig2_short}. According to both ab-initio (dots) and envelope-function (solid line) calculations,
the lowest exciton branch is three-fold degenerate within numerical accuracy (blue colour), and separated from the singlet branch (orange) by $J$, which is as large as
$\sim$ 20 meV for $\left|\mathbf{w}\right|\approx 0.15\cdot(2\pi)/a$,
for the ideal case of an isolated monolayer. For comparison,
in a GaAs quantum well $J\sim 20$ $\mu$eV is three orders of magnitude smaller \cite{Maialle1993}.

The tight-binding model gives us insight into the origin of $J$, as sketched in the inset of Fig.~\ref{Fig2_short}. As the exciton $e$ and $h$ wander around, they may hop onto the same Te site. 
This site is partially filled,
as a consequence of the hybridization of the $c$ and $v$ bands, with
finite probability for being either singly or doubly occupied. It is convenient 
to adopt a purely electronic picture for excitations. For single occupancy, two
kinds of excitation are allowed: those that flip the spin of the electron (left column in the inset)
and those that leave it unchanged (center column). In terms of Fermi operators, these excitations are respectively $\hat{c}_{\uparrow}^{\dagger}\hat{c}_{\downarrow}$ (spin triplet) and $\hat{c}_{\downarrow}^{\dagger}\hat{c}_{\downarrow}$ (singlet). For double occupancy, only the spin-singlet excitation is allowed (right column). Overall, the singlet excitation has lower kinetic energy than the triplet, but much higher interaction energy, since $J$ is roughly the on-site Coulomb repulsion. 

The giant exchange energy prevents the EI from displaying charge order. This is   easily seen at the onset of condensation \cite{Kohn1967b}, as the ground state, $\left|\Psi_{\text{EI}}\right>$,
mixes with the two degenerate excitons of momentum $\mathbf{w}$,
$\left|\psi_{\mathbf{w}}\right>$, 
and $\mathbf{-w}$, $\left|\psi_{\mathbf{-w}}\right>$,
\begin{equation}
\left|\Psi_{\text{EI}}\right>\approx\left|0\right>+\eta_{\mathbf{w}} \left|\psi_{\mathbf{w}}\right>
+ \eta_{\mathbf{-w}} \left|\psi_{\mathbf{-w}}\right>.
\label{eq:firstorder}
\end{equation}
Here the pristine ground state, 
$\left|0\right>$, has all $v$ states filled and $c$ states empty,
whereas the exciton projections are infinitesimal in the positive quantities $\eta_{\mathbf{w}}$ and
$\eta_{\mathbf{-w}}$, respectively.
Note that $\left|\Psi_{\text{EI}}\right>$
breaks the crystal periodicity of the pristine phase, 
since the excitons have finite   
momenta. 

The order parameter of the EI is the interband macroscopic coherence,
$\langle \Psi_{\text{EI}}| \hat{\psi}^{\dagger}_c\hat{\psi}_v|\Psi_{\text{EI}}\rangle$,
with $\hat{\psi}_v$ and $\hat{\psi}_c$ being the field operators of bands $v$ and $c$, respectively. 
At first order in $\eta$, the coherence is the superposition of the exciton wave functions: 
\begin{equation}
\left< \Psi_{\text{EI}}\right|\hat{\psi}^{\dagger}_c(x)\hat{\psi}_v(x') \left|\Psi_{\text{EI}}\right>\approx\eta_{\mathbf{w}}\,\psi_{\mathbf{w}}^*(x;x')\,+\,
\eta_{\mathbf{-w}}\,\psi_{\mathbf{-w}}^*(x;x').
\label{eq:firstorderbis}
\end{equation}
Within the same level of approximation, the charge displaced by the condensed excitons, $\Delta\varrho$, is
\begin{equation}
 \Delta\varrho(\mathbf{r})\approx
 \eta_{\mathbf{w}}\,\varrho_{cv,\mathbf{w}}(\mathbf{r})\,+\,
 \eta_{\mathbf{-w}}\,\varrho_{cv,\mathbf{-w}}(\mathbf{r})\,+\,\text{h.c.},
\end{equation}
with $\varrho_{cv,\mathbf{\pm w}}(\mathbf{r})$ being the charge displaced by the exciton of momentum $\mathbf{\pm w}$. Since the lowest-energy triplet excitons do not perturb the charge distribution, i.e., $\varrho_{cv,\mathbf{\pm w}}(\mathbf{r})=0$, there is no CDW. Charge order may only be caused by singlet excitons, which are blue-shifted by $J$. 

Since the exciton, $\psi_{\mathbf{\pm w}}$, is spin polarized, some of the authors proposed that the EI would be a spin density wave (SDW) \cite{Sun2022}. A magnetic structure, including the SDW, has also been suggested by other authors \cite{Kwan2021,Wang2023,ParraMartinez2025}. Here we
investigate the broken symmetry anew, after noting that the spin texture is undetermined
at first order in $\eta$. In fact, in Eq.~\eqref{eq:firstorderbis} the degenerate excitons have arbitrary phases, $\theta_{\mathbf{\pm w}}$, and spin polarization axes, $\mathbf{n_{\pm w}}$. Therefore, the two  contributions to the SDW may add either constructively or destructively, depending on the relative phase, $\theta_{\mathbf{w}}
- \theta_{\mathbf{-w}}$, and polarization axis alignement, $\mathbf{n_{\mathbf{w}}\cdot n_{\mathbf{-w}} }$. 

In order to treat the intervalley coupling between $\psi_{\mathbf{w}}$ and $\psi_{\mathbf{-w}}$  to all orders of $\eta$, we develop a full theory of condensation that builds on first-principles results \cite{long2026}. Importantly, as one moves deep into the EI phase (either by lowering the temperature, $T$, or enforcing the charge neutrality of the monolayer through electrostatic gating), the exciton wave functions, $\psi_{\mathbf{\pm w}}$, smoothly evolve into macroscopic condensate components, $\phi_{\mathbf{\pm w}}$. The latter mutually interact, as can be described by the self-consistent solution of a set of coupled gap equations, detailed in \cite{long2026}.

\begin{figure}[thb]
 \includegraphics[scale=0.26,trim={0.0cm 0.0cm 0.0cm 0.0cm},clip]{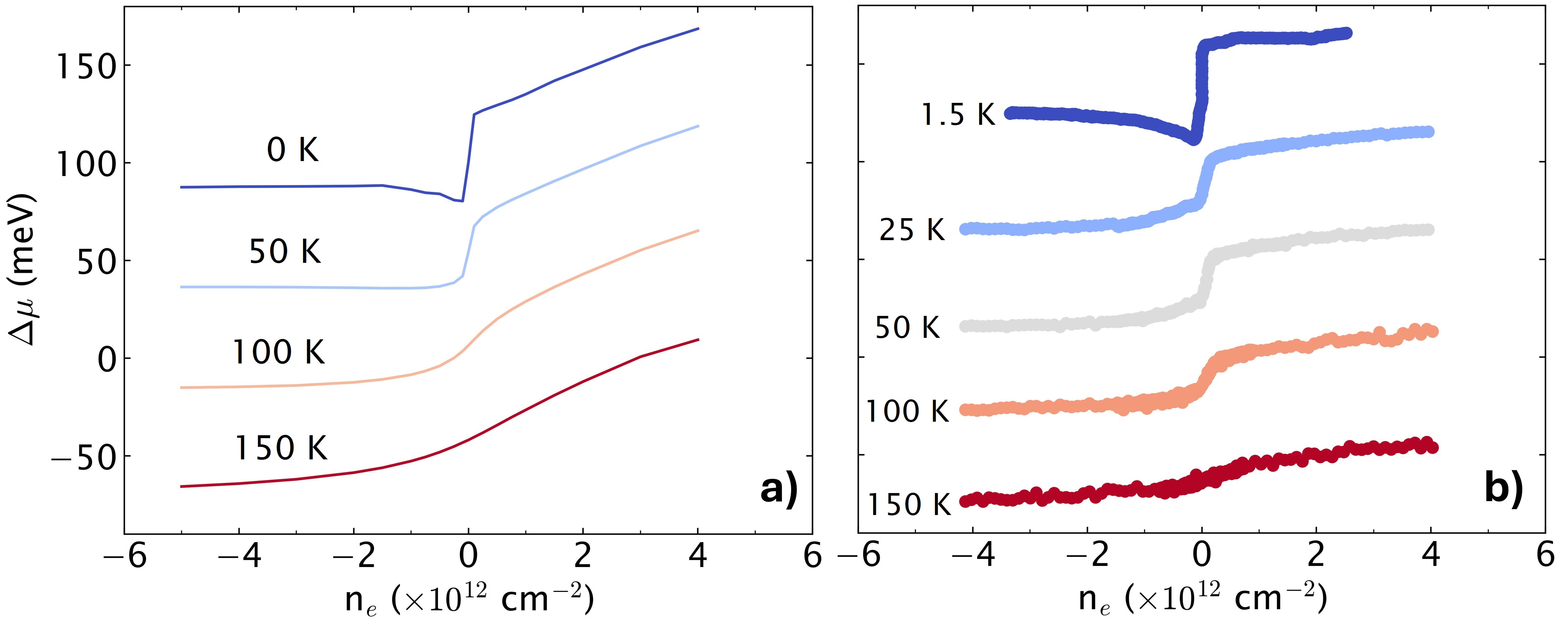} 
\caption{Predicted (a) and experimental (b) results for the chemical potential, $\mu$, vs gated charge density, $n_e$, for different temperatures, $T$.
In panel b), the data for $T=1.5$ K were obtained by measuring a graphene--WTe$_2$ hybrid device and  subtracting out the graphene density of states \cite{nota_exp}; the datasets for $T\ge 25$ K are from \cite{Sun2022}. 
\label{f:mu}
}
\end{figure}

The theory accounts for the key thermodynamic signature of the EI phase, the behavior
of the chemical potential, $\mu$, with the doped electron density, $n_e$, as illustrated in
Fig.~\ref{f:mu}. 
At the boundary between $h$ ($n_e<0$) and $e$ ($n_e>0$) doping, the observed steplike variation of $\mu$ at $T<100$ K (dark and light blue curves in panel b) directly measures the excitonic transport gap. The reason is that, when a charge carrier of energy $\mu$ is injected into the monolayer, 
it must freely move in the crystal, overcoming the energy that binds $e$ and $h$ together as excitons for $n_e\sim 0$.
Therefore, the sum between the $e$ and $h$ addition energies at charge neutrality, 
$\Delta\mu=\mu(n_e=0+)\,-\,\mu(n_e=0-)$, is the ionization energy of the exciton.  

Remarkably, a remnant of the step in $\mu$   
is still discernible experimentally above 100 K (orange trace of panel b), in spite of thermal fluctuations. 
Such a feature cannot be accounted for by an independent-particle picture \cite{Sun2022}, but is reproduced by the mean-field theory (panel a). The rational is that, for moderate $T\le 150$ K, the incoherent excitation of $e$-$h$ pairs empties the lowest states filled by the doped charge, Pauli blockading the formation of excitons \cite{Zittartz1967}. 
At higher temperatures thermal fluctations completely destroy the condensate \cite{nota_Mermin}. Intriguingly, at very low temperatures ($T=1.5$ K, blue curve in panel b),
$\mu$ displays a negative slope for $n_e<0$, pointing to the extreme instability of the system against $e$-$h$ pairing. We ascribe this behavior, reproduced by the theory (blue curve in panel a), to the joint effects of the flat $v$ band top and large exciton binding energy.   

\begin{figure}[thb]
  \includegraphics[width=0.48\textwidth]{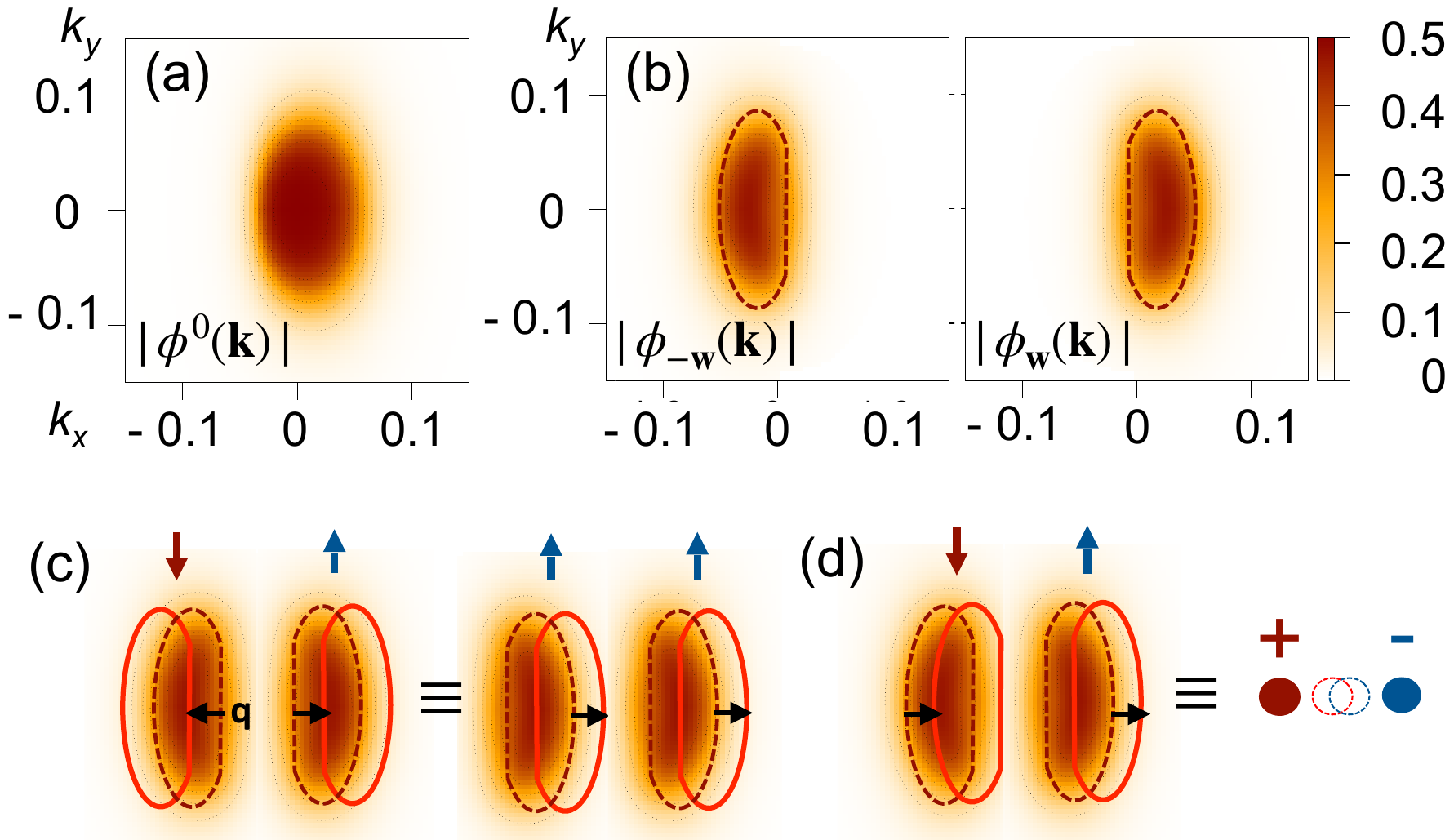} 
\caption{Condensate wave function and phase modes. (a) Contour map of the wave function, $\left|\phi^0(\mathbf{k})\right|$, derived by neglecting exciton degeneracy. (b) Components for valleys $\mathbf{\pm w}$, $\left|\phi_{\mathbf{\pm w}}(\mathbf{k})\right|$, from the full theory. (c) Sketch of the acoustic mode of the EI, namely an {\it out-of-phase} oscillation of the two condensate components. The dashed curves are the contour lines of $\left|\phi_{\mathbf{\pm w}}(\mathbf{k})\right|$ shown in panel b, the solid curves are the same isolines for the acoustic mode of momentum $\mathbf{q}$, which are shifted in $\mathbf{k}$ space (black arrows point to $\mathbf{q}$ displacement). Blue (red) arrows represent up (down) exciton spin components for the TRS scenario.  The mode is optically silent and generates a spin current, which oscillates in time with the frequency of the mode. Since TRS inverts both spin and $\mathbf{q}$, the spin currents on both sides of the `$\equiv$' symbol are the same.  (d) {\it In-phase} mode of the EI,  which is gapped and infrared active. The transition from ground to collective state causes a macroscopic electric dipole (sketched on the right hand side of `$\equiv$') to radiate, as electrons and holes oscillate (in separate bands) like plasmons of momentum $\mathbf{q}$.    
\label{f:Goldstone}
}
\end{figure}

We now employ the mean-field theory, motivated by the agreement in Fig.~\ref{f:mu}, 
to gain insight into the symmetry of the EI. We emphasize that the condensate wave function, $\phi_{\mathbf{\pm w}}$, is significantly deformed by intervalley interaction. This is illustrated by the bean-like shape of $\phi_{\mathbf{\pm w}}(\mathbf{k})$ in $\mathbf{k}$ space [Fig.~\ref{f:Goldstone}(b)], which departs from the symmetric oval derived by neglecting exciton degeneracy, $\phi^0(\mathbf{k})$ [Fig.~\ref{f:Goldstone}(a)].
This distortion originates 
from both the $c$ band edge anharmonicity and the Pauli exclusion principle. The latter prevents a hole from participating in both excitons of momenta $\mathbf{w}$
and $\mathbf{-w}$.
%The component of momentum $\mathbf{-w}$ is the inverted image of $\phi_{\mathbf{w}}(\mathbf{k})$, according to $\left|\phi_{\mathbf{-w}}(\mathbf{k})\right|=\left|\phi_{\mathbf{w}}(\mathbf{-k})\right|$.  

In spite of intervalley interaction, the condensate wave function depends on spin through  geometrical factors only:
\begin{equation}
\phi_{\mathbf{\pm w},\zeta_e;\zeta_h}\!(\mathbf{k})=
\left[\mathbf{M(n_{\pm w})}\right]_{\zeta_h;\zeta_e}
\left|\phi_{\mathbf{\pm w}}\!(\mathbf{k})\right|\,e^{-i\theta_{\mathbf{\pm w}}}.
\end{equation}
Here $\phi_{\mathbf{\pm w},\zeta_e;\zeta_h}$ is the macroscopic counterpart 
of the exciton wave function $\psi_{\zeta_e;\zeta_h}\!(\mathbf{k})$ of Eq.~\eqref{eq:exciton}, 
and $\phi_{\mathbf{\pm w}}$ is a complex quantity, whose modulus is shown in Fig.~\ref{f:Goldstone}(a) and phase is $-\theta_{\mathbf{\pm w}}$. The spin is encoded in the 
$2\times 2$ matrix 
$\mathbf{M(n)}=\boldsymbol{\sigma_x}\, n_x+\boldsymbol{\sigma_y}\,n_y + \boldsymbol{\sigma_z}\,n_z$,
through Pauli matrices and the polarization unit vector, $\mathbf{n}\equiv(n_x,n_y,n_z)$   
\cite{nota_spin}. 
Remarkably, the ground state energy depends on 
$\left|\phi_{\mathbf{\pm w}}\!(\mathbf{k})\right|$ only. Therefore, the mean field theory
is agnostic about the possibility of a SDW. 

It takes additional arguments to assess whether the EI exhibits spin modulation.
One obvious approach \cite{Halperin1968,Ando2006,Kwan2021} is to evaluate the effect of the small, residual terms of the Coulomb interaction, $\hat{H}_{\text{res}}$, which are not included in the kernels of Bethe-Salpeter and gap equations. By treating such terms as first-order corrections to the EI ground state energy, in \cite{long2026} we showed that the only nonvanishing contribution 
is the intervalley exchange interaction, 
\begin{equation}
\left<\Psi_{\text{EI}}
\right|\hat{H}_{\text{res}}\left|\Psi_{\text{EI}}\right> =
-J_{\text{inter}}\,\mathbf{n_{\mathbf{w}}\cdot n_{\mathbf{-w}} }\,\cos{\left(\theta_{\mathbf{w}}
+ \theta_{\mathbf{-w}}\right)}, 
\label{eq:exchangeinter}
\end{equation}
which favors parallel alignment of the exciton spins in the two valleys \cite{Kwan2021}, namely  
$ \mathbf{n_w}\cdot \mathbf{n_{-w}}=1$ with 
$\theta_{\mathbf{w}} + \theta_{\mathbf{-w}}=0$. This configuration leads to the constructive interference between the two valleys, and hence to a SDW, which breaks the time reversal symmetry (TRS) of the ground state.
Here $J_{\text{inter}}$ is a small positive screened quantity,  
whose bare magnitude is comparable to $J$. For the polarizability value used in Fig.~\ref{f:mu}(a), we obtain $J=6$ meV
and estimate $J_{\text{inter}}\sim$ 0.8 meV. 

However, the intervalley exchange interaction is counteracted by exciton-exciton correlations, which are relevant at low exciton 
density and responsible for the binding of biexcitons \cite{Brinkman1973a}. Though these correlations are absent in our theory, we may include their effect as follows. Since
the holes are more massive then the electrons, they mainly determine the exciton-exciton relative motion \cite{Brinkman1973b}. 
In order to bind excitons of momenta $\mathbf{w}$ and $\mathbf{-w}$  together, the wave function of the two holes' relative position must be nodeless \cite{Brinkman1973a}. The Pauli exclusion principle requires that the holes of the two excitons have opposite spins where they overlap in space. This allows for adiabatically connecting the `biexcitonic' and EI ground states
for vanishing exciton-exciton binding energy, $E_{\text{XX}}\rightarrow 0$.
In fact, the realization of the  
EI ground state invariant under TRS  
has opposite spin polarizations 
in the two valleys,
$\mathbf{n_{\mathbf{w}}}=-\mathbf{n_{\mathbf{-w}}}$ (and  $\theta_{\mathbf{w}}
= - \theta_{\mathbf{-w}}$), which is compatible with biexciton formation.
As
the valley contributions to the total spin polarization cancel out, there is no SDW \cite{nota_SDW}.

We can assess the robustness of the TRS state through the biexciton binding energy, $E_{\text{XX}}$.
From a variational calculation
\cite{long2026}, we estimate $E_{\text{XX}}$ to be in the range $1.5\,- 10$ meV.   
%From the value of the exciton binding energy inferred from Fig.~\ref{f:mu}(a), $E_X\sim110$ meV, and the curvatures of DFT band edges, we obtain $E_{XX}\sim 20$ meV after Refs.~\onlinecite{Brinkman1973b} and \onlinecite{Kleinman1983}. 
Since $E_{\text{XX}}$ is at least twice larger than $J_{\text{inter}}$, we expect the TRS realization of the EI to capture the actual broken symmetry. 

The lowest-energy collective excitations of the EI are oscillations of the macroscopic wave function phases, $\delta\theta_{\mathbf{\pm w}}$ \cite{Kohn1967b,Halperin1968,Gruner2000,Golez2020,Sun2020,Xuan2026}. At long wavelength, the phase mode results in a rigid shift of the condensate reference frame \cite{AndersonBook}. In principle, the acoustic character of the mode dispersion signals the  frictionless flow of the condensate. However, the  lattice usually distorts by coupling with excitons, which gaps the putative EI phase mode and prevents excitons from flowing coherently. Here, the lattice distortion is ruled out by the absence of a CDW, as demonstrated by the experimental observations \cite{Sun2022,Delgado2026}. Other dissipative channels may include spin-orbit interaction \cite{Varsano2020}, interband hybridization and Coulomb interaction terms allowed by symmetry \cite{Guseinov1973,Littlewood2008}, and disorder \cite{Cooper2020}. 
Remarkably, there are no intrinsic terms of the envelope-function Hamiltonian that
pin $\theta_{\mathbf{\pm w}}$, 
except for the intervalley exchange in Eq.~\eqref{eq:exchangeinter}. 

The term in Eq.~\eqref{eq:exchangeinter} allows for acoustic excitations, both phase modes and oscillations of the spin polarization axis, 
$\mathbf{n}_{\mathbf{\pm w}}$ (spin waves). We first focus on  the out-of-phase oscillation  $\delta \theta_{\mathbf{w}} = - \delta \theta_{\mathbf{-w}}$. In reciprocal space, this excitation rigidly shifts the amplitude distribution of $e$-$h$ pairs by the collective momentum $\mathbf{q}$, with opposite displacement in the two valleys, as sketched in Fig.~\ref{f:Goldstone}(c) \cite{Kohn1967b,Allender1974}. The mode is optically silent, as the exciton counterflow
cancels out both electric dipole and Raman tensor associated with intraband contributions (interband dipole transitions are forbidden). Importantly, the excitation from the TRS ground state gives rise to a spin current. The reason is that excitons that carry a polarized spin [arrows in Fig.~\ref{f:Goldstone}(c)] and flow in one direction provide the same spin current as those moving in the opposite direction with reversed spin. The softening of this phase mode for $\mathbf{q}\rightarrow 0$ hints at the spin superfluidity of the TRS ground state (see \cite{long2026} for a full discussion).   
 
In contrast, the in-phase mode sketched in Fig.~\ref{f:Goldstone}(d), where $\delta \theta_{\mathbf{w}} = \delta \theta_{\mathbf{-w}}$, is gapped. Since the mode is infrared active and has gap size $\sim J_{\text{inter}}$  much smaller than the transport gap, it provides a powerful handle for the experimental detection of macroscopic coherence through THz spectroscopy. Besides, we expect two linearly independent acoustic spin waves, which
conserve the relative alignment of the exciton spins in the two valleys, $\delta (\mathbf{n_{\mathbf{w}}\cdot n_{\mathbf{-w}} })=0$.   

In conclusion, we have shown how the excitonic insulator monolayer WTe$_2$ can break the crystal periodicity without giving rise to a charge or spin density wave. The surprising absence of coupling of the excitonic phase with the lattice, as well as the possibility of spin superfluidity, make the monolayer unique among all excitonic candidate materials studied so far. Our findings call for further experimental tests, which include optical detection of collective phase modes.  

\vspace{2mm}

Access to high performance computing resources was provided by the EuroHPC Joint Undertaking (JU) through the project EHPC-EXT-2022E01-022 and ISCRA, that granted access to the LEONARDO supercomputer, owned by the EuroHPC JU, hosted by CINECA (Italy). 
This work was supported in part by: 
the MaX -- MAterials design at the eXascale -- European Centre of Excellence, co-funded by the EuroHPC JU and Ministero delle Imprese e del Made in Italy (grant agreement No. 101093374); 
ICSC -- Centro Nazionale di Ricerca in High Performance Computing, Big Data and Quantum Computing -- funded by the European Union through the Italian Ministry of University and Research under PNRR M4C2I1.4 (grant CN00000013).

\bibliographystyle{./biblio/myrevtex2}
 
\bibliography{./biblio/ei,./biblio/biblio}

\end{document}